\documentclass[10pt,twocolumn,letterpaper]{article}
\usepackage[T1]{fontenc}
\usepackage{times}
\usepackage[margin=0.78in,top=0.75in,bottom=0.8in,columnsep=0.28in]{geometry}
\usepackage{microtype,graphicx,booktabs,array,amsmath,amssymb,float,xcolor}
\usepackage[numbers,sort&compress]{natbib}
\usepackage{xurl}
\usepackage[hidelinks,unicode,hyperfootnotes=false]{hyperref}
\newcommand{\sys}{TorchSpec}
\hypersetup{pdftitle={TorchSpec: A Framework for Disaggregated Speculative Decode Training},pdfauthor={Yubo Wang, Yinghui Liu, Qingyang Wu, Do\u{g}a\c{c} Eldenk, Yineng Zhang}}
\title{\textbf{\sys{}: A Framework for Disaggregated\\Speculative Decode Training}}
\author{Yubo Wang \qquad Yinghui Liu \qquad Qingyang Wu \qquad Do\u{g}a\c{c} Eldenk \qquad Yineng Zhang\\[3pt]\small LightSeek Foundation}
\date{}
\makeatletter
\renewcommand{\subsection}{\@startsection{subsection}{2}{\z@}%
  {-3.25ex plus -1ex minus -.2ex}{1.5ex plus .2ex}%
  {\normalfont\large\bfseries\raggedright\hyphenpenalty=10000}}
\long\def\@makecaption#1#2{%
  \vskip\abovecaptionskip
  \small\noindent\textbf{#1.} #2\par
  \vskip\belowcaptionskip}
\newcommand{\preprinttitle}{%
  \begin{center}
  {\LARGE\@title\par}\vspace{1.1em}
  {\large\fontfamily{lmr}\selectfont\begin{tabular}[t]{c}\@author\end{tabular}\par}
  \end{center}}
\makeatother

\begin{document}
\twocolumn[\begin{@twocolumnfalse}
\preprinttitle
\begin{center}\begin{minipage}{0.92\textwidth}
\textbf{Abstract.} Speculative decoding is a standard technique for accelerating inference of
frontier large language models (LLMs). Popular draft training algorithms,
such as EAGLE-3 and DFlash, require target hidden states for every token, and therefore a forward pass through a target
model with billions to trillions of parameters. For a frontier target such as
Kimi-K3, a commonly adopted data recipe contains about 300K samples of up to
64K tokens.{\renewcommand{\thefootnote}{\fnsymbol{footnote}}\footnotemark}
Existing approaches face challenges at this scale. Offline generation
writes tens of terabytes of hidden states before draft training can
begin. New examples require additional target computation. Changing the
target checkpoint or the captured layers can require regenerating the
entire set. Colocation shares GPUs between the target and the draft.
In our Kimi-K3 configuration at 64K context, the target weights and
the draft's training state under forward KL loss together exceed the
available memory per GPU.
Fitting both models would require further sharding, activation
recomputation, or sequence truncation. Colocation also fixes the ratio of inference to training capacity,
even though the bottleneck shifts across workloads. To address these
challenges, we present \sys{}, a training framework for speculative decoding
that disaggregates target inference and draft training into independently
sized GPU pools connected by a store that streams target states through
bounded memory. We also designed an offline replay mode for draft
training algorithms that benefit from multiple epochs over the same
data, such as DSpark and DFlash. We used \sys{} to train the released
Kimi-K3 drafts (EAGLE-3, DFlash2~\cite{chen2026dflash} and
DSpark~\cite{cheng2026dspark}) at context lengths of up to 64K without
writing hidden states to storage. A single DSpark training run processed
about 2.18B input tokens in 1.1K GPU-hours. The DFlash2 draft improves serving throughput over non-speculative
decoding by 2.1$\times$ at concurrency 1 and 1.16$\times$ at concurrency
32. Since its release, \sys{} has been widely adopted in
industry, and other systems build on it. \sys{}'s design also lays the
foundation for online draft training where samples are collected from a
running inference service.
\end{minipage}\end{center}\vspace{1.1em}
\end{@twocolumnfalse}]
{\renewcommand{\thefootnote}{\fnsymbol{footnote}}\footnotetext{\enspace The Kimi-K3 draft collection was trained on 300K examples from the \texttt{kimi-mtp-dataset}, regenerated, at a 64K maximum context~\cite{eldenk2026k3collection}.}}
\setcounter{footnote}{0}

\section{Introduction}
\label{sec:intro}

\begin{figure*}[t]
\centering
\includegraphics[width=0.98\textwidth]{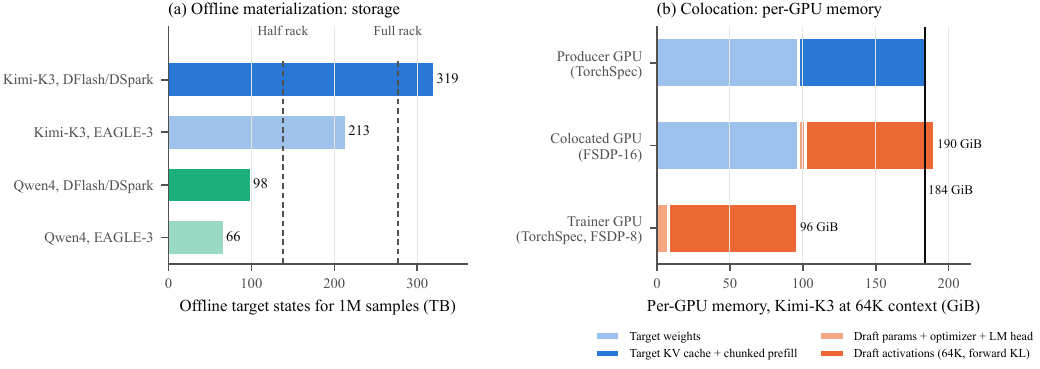}
\caption{Storage and memory limits. (a) Offline storage for 1M samples
in bf16. The larger hidden dimension of Kimi-K3 (7,168 vs. 2,048
for Qwen4) accounts for its larger storage footprint despite its
shorter mean sample length (3.7K vs. 4.0K tokens).
We store the final hidden state plus three intermediate states
for EAGLE-3 or five for DFlash and DSpark. Dashed lines show the local NVMe capacity of half a DGX GB200 rack
(9 compute trays) and a full rack (18 trays), at 15.36\,TB per tray.
Only the Kimi-K3 DFlash/DSpark cache exceeds a full rack. When \sys{} streams states, it writes none to storage; it keeps them in a fixed
host-memory buffer (1\,TB in our Kimi-K3 runs), independent of dataset size.
(b) Per-GPU memory for Kimi-K3 at 64K context. Target weights are the
production configuration. Draft state and 64K activations (forward KL) are
measured on one GB200. Placing the draft on a target GPU exceeds 184\,GiB
before any KV cache is allocated.}
\label{fig:limits}
\end{figure*}

Speculative decoding accelerates LLM inference. A small draft model proposes
tokens, and the target model verifies them in one forward
pass~\cite{leviathan2023fast,chen2023accelerating}. Speculative decoding is
now a default component of frontier-model serving, and its speedup depends
mainly on how closely the draft matches the target. Modern drafts such as
EAGLE-3 learn from the target's intermediate hidden states over several
prediction positions~\cite{li2025eagle3}, so draft training requires a
forward pass of the frozen target over the entire training set.

For production-scale targets, the target model dominates the cost of draft
training. The draft has a few billion parameters at most. The
target has hundreds of billions to trillions of parameters and needs a
multi-node inference deployment of its own. In our Kimi-K3 training, one
target replica occupies sixteen GB200 GPUs (TP8/PP2) and takes 97\,GiB of
weights per GPU before any KV cache or activations. A commonly adopted data
recipe for a Kimi-K3 draft contains about 300K samples with a maximum
context of 64K tokens. We first consider two common approaches to draft training, offline
materialization and colocation. At this scale, they face three challenges.

\emph{G1: Offline regeneration.} Offline materialization runs the target
once over the training set and writes the hidden states to storage. Training
starts only after generation finishes. For a single 64K-token Kimi-K3 sample, the captured states occupy
3.5\,GiB for EAGLE-3 and 5.25\,GiB for DFlash and DSpark. A DFlash/DSpark cache of 300K
Kimi-K3 samples takes 95.8\,TB. At 1M samples it takes 319\,TB, compared
with 213\,TB for EAGLE-3 (Figure~\ref{fig:limits}a). A DGX GB200 rack in
NVIDIA's DGX SuperPOD reference architecture has 276.48\,TB of local NVMe
storage~\cite{nvidia2025dgxgb200}. Long-term training is expected to reach
1--2M samples. At 2M, the DFlash/DSpark cache would occupy about
640\,TB, more than two racks can hold. These states are valid for only one combination
of training data, target checkpoint and captured layers. In our deployment,
the data and capture settings changed between runs, and each change puts a full generation pass,
and tens of terabytes of writes, in front of the first training step.

\emph{G2: Colocation memory.} Colocation avoids writing hidden states to disk, but the target
and the draft share the same GPU memory. In our Kimi-K3 configuration,
target weights occupy 97\,GiB per GPU. With the draft sharded across
the 16 GPUs of one target replica, its training state and activations
for one 64K sample under forward KL require another 93\,GiB per GPU.
The total of 190\,GiB exceeds the 184\,GiB on each GB200 before any
KV cache is allocated (Section~\ref{sec:memory}). A 32K context limit
reduces activation memory but truncates the longest samples.

\emph{G3: Fixed ratio.} Colocation couples the capacities of target
inference and draft training. Across 56 runs, training limited
throughput in all 17 Qwen3-8B runs with an even split. For Kimi-K3,
inference was still the bottleneck in 27 runs with 32 target
GPUs and eight trainer GPUs (Table~\ref{tab:regimes}).

Our thesis is that when the target needs its own multi-node deployment,
target inference and draft training should run in separate GPU pools. Each
pool should have its own size and parallel layout, and the pool sizes should
be adjusted from measured capacities. \sys{} implements this design.
Inference engines (vLLM or SGLang) publish target states to a distributed
tensor store, and training ranks fetch them by key. Our implementation
uses Ray for orchestration and Mooncake~\cite{qin2024mooncake} for tensor
storage and transfer. The states are streamed: a bounded
buffer replaces the offline store, so training starts with the first
published states and no states are written to storage (G1). For multi-epoch
training, \sys{} also supports replay when the target states fit on local
NVMe. The system writes the states once, and the trainer reads them in each
epoch without rerunning the target
(Section~\ref{sec:replay}). On a single GB200 node, peak local
throughput reaches 15.19\,GB/s for writes and 26.64\,GB/s for reads
(Section~\ref{sec:plane}). The trainer GPUs do not hold target weights, so no GPU holds
both the target and the draft (G2). We can tune the producer's parallel layout and scheduler budget
for prefill throughput independently of the trainer
(Section~\ref{sec:layout}). \sys{} measures the capacity of both
pools at run time so that the operator can assign more GPUs to
the bottleneck pool (G3).

This paper makes the following contributions.
\begin{itemize}
\setlength{\itemsep}{1pt}
\item The design of \sys{}, the first open-source draft-training
system, to our knowledge, that runs target inference and draft training
in separate GPU pools (Section~\ref{sec:related}). A bounded distributed
tensor store streams target states to the trainers, which reconstruct
the logits locally (Section~\ref{sec:design}).
\item A replay mode that distributes target states across local NVMe
drives for reuse in later passes. We show when replay saves GPU-hours
and when it shortens training time (Section~\ref{sec:replaycost}).
\item A study of 35 Kimi-K3 training runs and controlled tests of
independent scaling (Sections~\ref{sec:largescale} and~\ref{sec:eval}).
Once training became the bottleneck, activating a second trainer GPU
on the same node raised throughput by 55\%. Adding a third target
replica on 16 more GPUs raised it by 4\%.
\end{itemize}
The code is publicly
available.\footnote{\href{https://github.com/lightseekorg/TorchSpec}{\nolinkurl{github.com/lightseekorg/TorchSpec}}}

\section{Workload and Design Requirements}
\label{sec:motivation}

\subsection{Target States for Draft Training}
An EAGLE-3 training sample includes input tokens, selected intermediate target
states, and a supervision mask. The target is frozen. The draft learns to
predict target outputs while conditioning on the selected states, and
training-time test unrolls several prediction positions~\cite{li2025eagle3}.
Increasing the unroll depth adds draft computation and activation memory.
By default, EAGLE-3 trains on every position selected by the supervision
mask. DFlash and DSpark~\cite{chen2026dflash,cheng2026dspark} sample a
limited number of anchor positions per example and predict a block of
tokens from each anchor. In a later epoch, they can sample different
anchors from the same sequence while reusing its target states.

The sequence length determines how much context is available at each
supervised position. Truncating a long conversation removes that context from
training even when the deployed target accepts it. Training length also
affects served acceptance. In controlled ablations on our Kimi-K3 DFlash and
EAGLE-3 drafts, with the same recipe and data distribution, raising the
training cap above 16K tokens increased served acceptance length on
SPEED-Bench by 2.1--5.7\% overall and by 8.0--10.1\% on long generations at
maximum reasoning effort. The released DFlash2 draft also kept its acceptance
length on RULER inputs of 128K tokens, twice its training
length~\cite{lightseek2026k3dflash}. We trained our Kimi-K3 production drafts
at up to 64K context (Section~\ref{sec:largescale}).
Increasing sequence length adds work to both the target and draft and
increases the amount of state that must be retained or transferred.

The states required by the draft determine the transfer volume. Let $L$ be sequence
length, $d$ the target hidden width, $k$ the number of auxiliary state vectors,
and $b$ their bytes per element. If the trainer also needs the final hidden
state, the representation occupies
\begin{equation}
S(L,k) = L\bigl((k+1)db+8\bigr)
\label{eq:statebytes}
\end{equation}
bytes including int64 token IDs, before masks and metadata. For $d=7,168$,
$k=3$, $b=2$, and $L=131,072$, this is approximately 7\,GiB. At $L=65,536$,
layouts with three or five auxiliary vectors plus the final hidden state
require approximately 3.5\,GiB or 5.25\,GiB, respectively.

\subsection{Memory and Storage Requirements}
\label{sec:memory}
Colocation shares device memory between the target and the draft: target
weights
and inference state sit next to draft parameters, optimizer state and
training activations.

Figure~\ref{fig:limits}b shows the per-GPU memory of Kimi-K3 at 64K
context. In the production TP8/PP2 layout, target weights take 96.97\,GiB per
GPU. The producer uses the remaining 87\,GiB for the KV cache and prefill
activations, and chunked prefill bounds the activations, so the producer ran
at 64K in production.

We measured the production draft (3.8B parameters, 2.6B trainable)
on one GB200. Its bf16 weights, fp32 master copy and gradients, AdamW
state and the frozen target LM head occupy 48.8\,GiB. Each trainer GPU
retains a 2.19\,GiB copy of the head. Sharding the remaining state
across 16 GPUs leaves 5.1\,GiB per GPU. One 64K sample at unroll depth four
adds 88.1\,GiB of activations, measured under forward KL. Target weights
and the draft therefore need 190\,GiB per GPU, more than the 184\,GiB on the device, before any KV cache is allocated.

The target weights leave 87\,GiB per GPU. At 64K, the draft
activations alone exceed that budget. To keep the full sequence
with the same target layout, we can partition activations across GPUs
with sequence parallelism or recompute them during backpropagation.
Shortening the sequence to 32K reduces draft activations to
39.4\,GiB. At 16K they occupy 22.6\,GiB. With separate pools, we
can keep the full 64K sequence. The draft uses 96\,GiB per trainer
GPU with eight-way sharding, and the inference GPUs retain their
full budget for target weights, the KV cache and prefill.

Offline materialization instead stores the states of every sample.
For EAGLE-3 on Kimi-K3, Eq.~\ref{eq:statebytes} gives 57,352 bytes per
token. A training set of 150.8M tokens therefore requires 8.65\,TB of
storage. Production training uses several training sets
and several draft architectures over the same target.

\subsection{Inference Throughput}
\label{sec:layout}

During draft training, the producer runs a prefill-only workload.
We therefore optimize for maximum prefill throughput and keep enough
requests in flight to saturate the engine. For Kimi-K3 on 16 GB200 GPUs, we measured prefill and hidden-state
extraction without writing the states to the store. With TP8/PP2 and
asynchronous scheduling, increasing the number of submitted 8K requests
from one to 64 raised prefill throughput from 21K to 40K tokens/s and
mean GPU utilization from 62\% to 98\%. The engine ran at most 32
requests at a time. With synchronous scheduling, throughput stayed
near 21K tokens/s at every queue depth. At 64 submitted requests, TP16 and TP8/PP2 both reached 98\%
mean GPU utilization with asynchronous scheduling. TP16 processed
26K tokens/s and TP8/PP2 processed 40K. We therefore compare
layouts by throughput.

\begin{figure*}[t]
\centering
\includegraphics[width=0.98\textwidth]{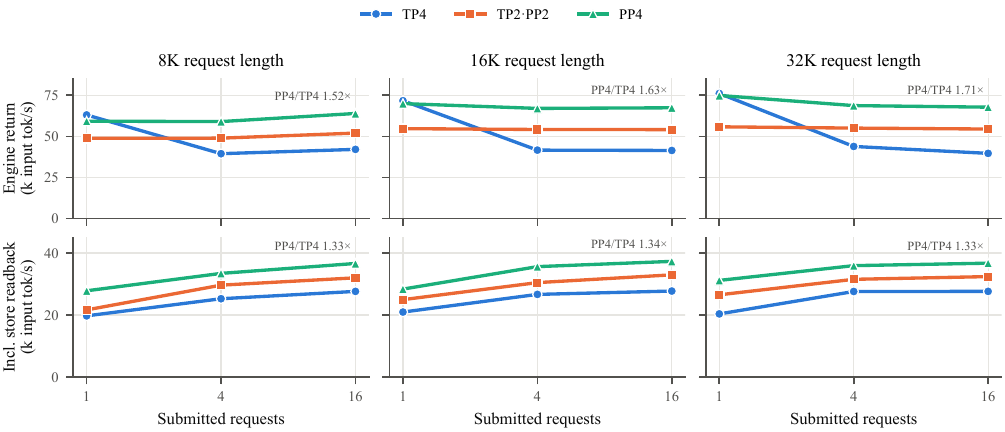}
\caption{Producer throughput for Qwen3.5-27B on four GB200 GPUs. The top
row measures throughput until the engine returns the state metadata.
The bottom row includes a serial readback over TCP on the same host.
No trainer runs in either case. We submit all requests together and
run up to eight at a time. Each point shows the highest median
throughput over five scheduler budgets, with four timed calls per
budget after warm-up. Labels compare PP4 with TP4 at 16 requests.}
\label{fig:n3}
\end{figure*}

To see how the number of requests in flight affects the choice of
layout, we compare TP4, TP2$\cdot$PP2 and PP4 for Qwen3.5-27B on
four GB200 GPUs. At each request length (8K, 16K and 32K), we sweep
scheduler budgets of 2K, 4K, 8K, 16K and 32K tokens per step
(Figure~\ref{fig:n3}). When we time a single 8K request up to engine return, TP4 processes
63K tokens/s and PP4 processes 59K. With 16 such
requests, TP4 processes 42K tokens/s and PP4 processes 64K.
PP4 also leads at 16K and 32K, reaching 1.63$\times$ and 1.71$\times$
the throughput of TP4, respectively. A layout chosen for single-request latency can therefore
be ill-suited to a producer that keeps many requests in flight.

We tune the scheduler budget separately for each layout. With 16 requests of 8K tokens each, TP4 peaks at
a budget of 32K tokens per step and PP4 at 4K. Using the TP4 budget
for PP4 reduces its throughput from 64K to 40K tokens/s.

Including a serial readback from the store on the same host
changes the ranking even for a single 8K request
(Figure~\ref{fig:n3}, bottom row). TP4 delivers 20K tokens/s
and PP4 delivers 28K. With readback, PP4 leads at every
request count and length we tested. \sys{} lets us tune the producer
layout and scheduler budget independently of the trainer.

\subsection{Balancing Inference and~Training~Capacity}
\label{sec:matching}
The target and draft have different costs per sample. Target inference depends
on model size, parallelism, and sequence length; draft optimization also depends
on the unroll, loss, and activation strategy. Let $r_i$, $r_x$, and $r_t$ denote
state-production, transfer, and training capacities expressed in the same
unit of useful training work. In a stable pipeline,
\begin{equation}
r_{\mathrm{useful}} \leq \min(r_i,r_x,r_t).
\label{eq:rate}
\end{equation}
For variable-length samples, sample counts alone are insufficient: the useful
work should count position-1 supervised tokens committed to optimizer steps,
once per example regardless of unroll depth. Transfer capacity must account
for the bytes required by those samples.

A buffer lets stages overlap but cannot raise the capacity of the
slowest stage. To compare allocations of $N$ identical GPUs, let $a$
and $b$ be the GPU-seconds of inference and training per unit of work.
With linear scaling and negligible transfer and scheduling costs,
$n$ target GPUs give a rate of
\begin{equation}
r_{\mathrm{split}}(n)=\min\left(\frac{n}{a},\frac{N-n}{b}\right).
\label{eq:fixedbudget}
\end{equation}
The two rates balance at $n^*/N=a/(a+b)$. We compare feasible
allocations near this share using the measured costs
(Section~\ref{sec:telemetry}).

\subsection{Design Goals}
\label{sec:goals}

Table~\ref{tab:approaches} compares offline materialization and colocation
with the two modes of \sys{}. Each existing approach removes one
cost by adding another. Offline materialization runs the target in a separate job, but the
space needed to store its hidden states grows with the training set. Changing the
input tokens of a sample requires running the target again on that sample.
Colocation needs no storage, but the target and the draft share one memory
budget, one
parallel layout and one ratio of target to trainer GPUs. From problems G1--G3
and the measurements above, we derive six design goals.

\begin{itemize}
\setlength{\itemsep}{1pt}
\item[\textbf{R1}] \textbf{Bounded state footprint.} The memory held for
target states should not grow with the training set, and states that are
used once should not reach storage (G1).
\item[\textbf{R2}] \textbf{Target and draft on separate GPUs.} Trainer GPUs should have room for long-context activations without
also running target inference (G2, Section~\ref{sec:memory}).
\item[\textbf{R3}] \textbf{Independent sizing and layout.} Each pool should
choose its own GPU count and parallel layout, because the target-to-trainer
ratio at balance varies across workloads (G3) and the best producer layout
differs from a serving layout (Section~\ref{sec:layout}).
\item[\textbf{R4}] \textbf{Overlapped, bounded transfer.} State transfer should
overlap with inference and training, and buffered state should stay within a
fixed memory budget when the two rates differ (Section~\ref{sec:matching}).
\item[\textbf{R5}] \textbf{Observable bottleneck.} The system should measure
producer and trainer capacity on every run, so that the split can follow
measured capacities rather than a fixed ratio (Eq.~\ref{eq:fixedbudget}).
\item[\textbf{R6}] \textbf{Reuse across passes.} States that serve more than
one pass should be captured once and read back in later passes, so that
those passes run no target inference (Section~\ref{sec:replaycost}).
\end{itemize}
Section~\ref{sec:design} addresses R1 and R4 with a bounded store and
asynchronous execution with backpressure, R2 and R3 with independent compute
pools, R5 with runtime capacity measurement, and R6 with the store's replay mode.

\begin{table*}[t]
\centering
\caption{Target states over $E$ epochs. Disk space is for Kimi-K3 EAGLE-3 (150.8M tokens).
Peak rates are in GB/s. Percentages use the four drives' combined ratings
of 16.0\,GB/s for writes and 27.2\,GB/s for reads (Section~\ref{sec:plane}).}
\label{tab:approaches}
\small
\setlength{\tabcolsep}{3pt}
\renewcommand{\arraystretch}{1.17}
\begin{tabular*}{\textwidth}{@{\extracolsep{\fill}}lllcrcc@{}}
\toprule
& & & & & \multicolumn{2}{c}{\textbf{I/O BW Util}} \\
\cmidrule(l){6-7}
\textbf{Method} & \textbf{Execution} & \textbf{Training I/O} & \textbf{Target passes} & \textbf{Disk space} & \textbf{Write} & \textbf{Read} \\
\midrule
Other offline & Separate jobs & File read + deserialize & 1 & 8.65\,TB & --- & --- \\
Colocated & Shared GPUs & GPU memory & $E$ & None & --- & --- \\
\midrule
\sys{} streaming & Concurrent pools & Host RAM $\to$ network & $E$ & None & --- & --- \\
\sys{} replay & Separate jobs & NVMe $\to$ network & 1 & 8.65\,TB & 15.19 (94.9\%) & 26.64 (98.0\%) \\
\bottomrule
\end{tabular*}
\end{table*}

\section{System Design}
\label{sec:design}

\sys{} uses an asynchronous producer--consumer pipeline to overlap target
inference, state transfer, and draft training. Buffered target states allow
producers to prepare later samples while trainers optimize the current batch.
The control plane carries sample descriptors and coordinates dispatch
and backpressure. On the data plane, producers publish target states
to a distributed tensor store, and training ranks retrieve them
directly by key.

\begin{figure*}[t]
\centering
\includegraphics[width=0.98\textwidth]{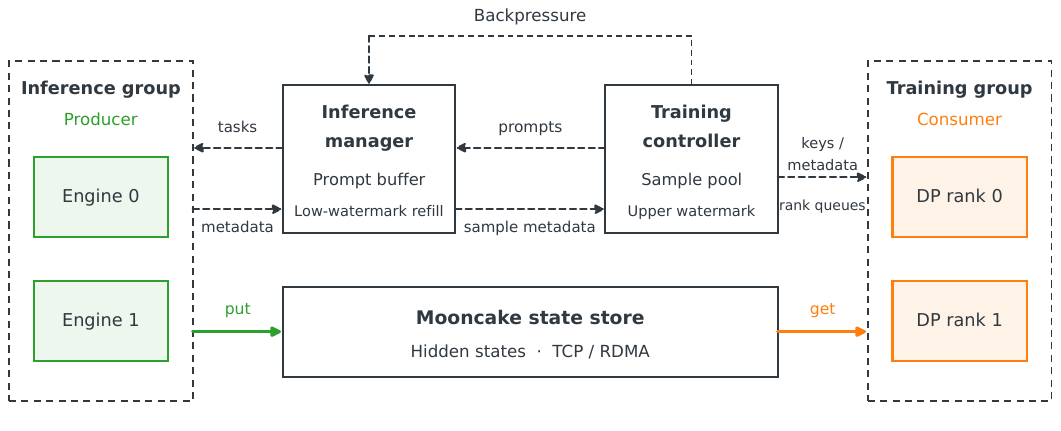}
\caption{Asynchronous producer--consumer execution in \sys{}. Dashed arrows
carry prompts, sample metadata, and backpressure; solid arrows carry tensors
through Mooncake. The inference manager refills its prompt buffer below a low
watermark. The training controller assigns sample descriptors to rank queues;
its sample-pool upper watermark pauses new inference dispatch until occupancy
falls below the limit. These thresholds govern different queues. Inference,
state transfer, and training overlap across samples.}
\label{fig:architecture}
\end{figure*}

\subsection{Independent Compute Pools}
\sys{} separates target inference, draft training, and orchestration
(Figure~\ref{fig:architecture}). An inference group contains one or more
engine instances. Each instance can span several GPUs through its own target
parallelism. The training group runs the PyTorch draft trainer adapted from
SpecForge in a separate process group. Its data-parallel and sharding configuration follows the draft
workload. The draft can use replicated training while the target uses \mbox{tensor}
and pipeline parallelism. When the draft and its training state fit on each
GPU, we generally use distributed data parallelism (DDP) to avoid the
parameter all-gathers required by full sharding.

The job launcher creates separate inference and training actors through Ray
placement groups~\cite{moritz2018ray}. The training controller owns the
prompt source, a sample-metadata pool, and queues for the data-parallel ranks.
An inference manager fetches prompts and schedules engine requests. Training
ranks receive sample assignments and fetch the corresponding target states.
GPU allocations and parallel layouts are configured at launch.

\subsection{State Transfer and Ownership}
Producers and training ranks identify tensors by key. A producer can
therefore publish a sample without knowing which rank will read it.
We use Mooncake~\cite{qin2024mooncake} to implement the distributed
tensor store. It supports transfers over RDMA, TCP and multi-node NVLink. The
Kimi-K3 scaling experiments used RDMA (Section~\ref{sec:k3-scaling}). The
streaming experiment in Section~\ref{sec:replaycost} used multi-node NVLink.
A sample follows two paths. The inference manager sends prompt batches to
engines in round-robin order, subject to a concurrency limit. Each engine
publishes target tensors to Mooncake and returns metadata: a sample identifier,
store keys, tensor shapes and dtypes, and supervision information such as a
packed loss mask. The manager forwards this metadata to the training controller.

Once enough samples are available for a training dispatch, the controller
partitions their descriptors across data-parallel ranks and places them in
per-rank Ray queues. Each rank reads its assigned descriptors and retrieves
the tensors directly from Mooncake. Thus Ray carries task and sample metadata,
while Mooncake carries the hidden-state payloads. Metadata may arrive before
asynchronous tensor publication has finished; receiving a descriptor alone
does not make its tensors ready for use.

In streaming mode, both inference and training nodes can contribute
host memory to Mooncake. In our deployments, the inference nodes
alone usually provide enough capacity, leaving host memory on the
training nodes available for activation offloading. With vLLM, one tensor-parallel rank per pipeline
stage publishes that stage's hidden states.
An off-device buffer separates the lifetime of a produced state from the
moment a trainer consumes it. This permits many producers and consumers
without requiring a permanent rank-to-rank pairing.

The reader waits for every key named by a sample's manifest before moving its
tensor bytes. Incomplete fragments therefore do not become a training sample.
Workers report failures to the controller.

\subsection{Asynchronous Execution with Backpressure}
The training controller assigns samples to data-parallel ranks in
batches. With gradient accumulation, several dispatches can contribute
to one optimizer step. The training ranks synchronize at each update,
while inference engines continue to produce states for later batches.

Our goal is to hide the cost of publishing hidden states behind
the computation of subsequent requests. Under pipeline parallelism,
different ranks produce different layers of the same sample and may
finish at different times. Each rank can publish its fragment once
the corresponding GPU writes have completed. The trainer waits
for all fragments before using the sample.

The transfer path determines when the inference engine can reuse
its GPU buffers. In the host-staged path, a separate CUDA stream
copies completed states into pinned memory. Once the copy completes,
the engine can reuse the GPU buffers while the transfer continues
from the pinned buffers. With direct RDMA writes from GPU memory,
the source buffers must remain valid until the transfer completes.
The inference loop checks completed operations for errors without
waiting for all outstanding writes at every step.

Even with asynchronous transfers, retaining these buffers can
delay the admission of new requests and reduce inference throughput.

Two thresholds on the control plane regulate inference. The inference
manager refills its prompt buffer when the number of queued prompts
falls below a low watermark. When the training controller's pool of sample descriptors
reaches its limit, the manager pauses both prompt fetching and new
inference requests. It resumes when the pool falls below the limit.

Dispatch frees a slot in the descriptor pool. The corresponding tensors
can still occupy space in the store while the training rank waits to
read them. Once the training rank has retrieved the tensors, it
removes the corresponding keys from Mooncake. The store must also accommodate samples of different lengths
and transfers in flight.

To sustain training throughput, the system must overlap the processing
of the current batch with the preparation of the next. Let $Q(t)$ be
the number of bytes in the store at time $t$. In steady state, Little's
law~\cite{little1961queue} gives the mean occupancy
\begin{equation}
\overline{Q} = \lambda_{\mathrm{bytes}}\,\overline{W}_{\mathrm{bytes}},
\label{eq:store-occupancy}
\end{equation}
where $\lambda_{\mathrm{bytes}}$ is the mean arrival rate in bytes/s and
$\overline{W}_{\mathrm{bytes}}$ is the mean time from admission to
reclamation for each byte.

Let $P(t)$ and $C(t)$ count the bytes added and reclaimed since the
start of the run. To avoid throttling inference on a given trace,
the store capacity $M$ must cover the peak occupancy,
\begin{equation}
M \geq \max_t Q(t) = \max_t [Q(0)+P(t)-C(t)].
\label{eq:store-capacity}
\end{equation}
A longer delay between dispatch and retrieval can therefore increase
the required capacity even at the same queue limit.

\subsection{Offline Capture and Replay}
\label{sec:replay}
\begin{figure*}[t]
\centering
\includegraphics[width=0.98\textwidth]{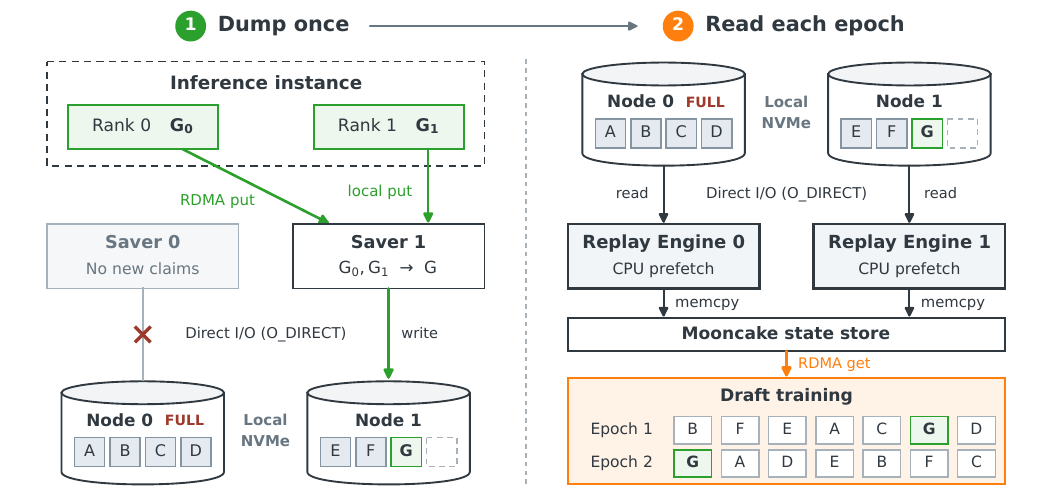}
\caption{Offline capture and replay. Node 0 is full, so saver 1 assembles
sample G on node 1 (left). In each subsequent training epoch, both replay
engines read their local records and publish them to Mooncake (right).
The trainer can shuffle samples across nodes.}
\label{fig:offlinedesign}
\end{figure*}

In streaming, both pools run at once and a state is held only until a trainer
consumes it. Replay mode (Figure~\ref{fig:offlinedesign}) runs the pools
one after the other and keeps the states on the nodes' local NVMe in between (R6).
A capture job runs the inference pool alone. The engines publish states to
the store, and a saver on each node writes the states buffered on that node
to its NVMe. A replay job runs the training pool alone, for any number of
passes. A CPU replay engine on each node that holds samples reads them and
publishes them to the store, and the
training ranks fetch them as they fetch streamed states.

The inference manager chooses a node for each prompt batch before it sends
the batch to an engine. Among the nodes with disk and buffer room for the
whole batch, it skips any whose buffer is fuller than the emptiest by more
than a tenth of its capacity, and it picks the node that has received the
fewest bytes. If disk space is available but no buffer has room for the
batch, the manager waits for space (R1, R4). Once a saver reports that its disk is full, the inference manager
skips that node for subsequent batches
(Figure~\ref{fig:offlinedesign}). If no node has enough disk space for the
batch, capture stops before publishing the dataset index.
The engine publishes the batch's states directly into the chosen
node's buffer. With a pipeline-parallel target, each stage publishes its
layers to that node, where the saver assembles one complete record per
sample.

A saver releases a batch's buffer space only after the write is durable.
Slow writes can therefore stall inference even when there is ample
disk space. Each saver prepares records on several threads and starts
preparing the next batch while the previous write is in progress.
We evaluate the effect of placement and concurrent writes in
Section~\ref{sec:plane}.

In Figure~\ref{fig:offlinedesign}, the trainer reads sample G sixth in the
first epoch and first in the second. G stays on node 1 throughout. The inference
manager uses the dataset index to route both requests to that
node's replay engine. For
high-bandwidth transfers across nodes, Mooncake can use RDMA or multi-node
NVLink (MNNVL). Because every training rank can fetch G through Mooncake,
the trainer can shuffle the entire dataset without moving records between
disks.
Replay verifies each
record's checksum before it publishes the record, and a mismatch stops the
job. Each node stores complete samples, so a disk failure leaves the
samples on other nodes intact.

\subsection{Reconstructing Target Logits}
The loss needs target predictions, but transferring their full logits would
make the vocabulary dimension part of the communication volume. For a 128K-token sequence in bf16, transferring all 163,840 logits
per position would require 40\,GiB, compared with 1.75\,GiB for
the final hidden states of width 7,168. Instead, the producer sends the final hidden state,
and the trainer applies the frozen target output projection. If the capture
point precedes the target's final normalization, the trainer also applies that
normalization before projection. This ordering is part of the interface.

Recomputation trades trainer computation for network traffic. For vocabulary
size $V$ and bf16 payloads, transferring logits costs $2LV/B$ seconds at bandwidth $B$ in
bytes/s. Transferring the final hidden state and applying the dense output
projection costs $2Ld/B+2LdV/F$, where $F$ is effective projection throughput
in FLOP/s. Shared auxiliary-state traffic cancels. For $V>d$, recomputation
has the lower modeled cost when $F>dVB/(V-d)$.
If both paths already require the final hidden state, its transfer also
cancels and the condition reduces to $F>dB$. These comparisons exclude
normalization, memory traffic, overlap, and competing trainer work.

\subsection{Target-State Interface}
\sys{} uses SGLang and vLLM to run the target
model~\cite{torchspec2026blog,zheng2024sglang,kwon2023vllm}. The producer
exports the states required by the selected draft objective. Tokens, masks,
layer identities, and normalization conventions define the interface consumed
by the trainer. When extraction spans pipeline ranks, a manifest records the
fragment order and the reader checks token IDs before reconstruction.

Sample keys and supervision metadata let workers consume states across
pool sizes.

\subsection{Runtime Capacity Measurement}
\label{sec:telemetry}
In steady state the two pools process samples at the same average
rate. To identify the bottleneck, \sys{} measures their capacities
while busy. For producer capacity $I$, the inference manager divides
the number of samples in recent batches by their total execution
time and multiplies by the maximum number of concurrent batches.
Trainer capacity $T$ is the global batch size divided by the optimizer
step time measured with CUDA events, excluding the wait for data.

With $p$ producer GPUs and $q$ trainer GPUs, $a=p/I$ and $b=q/T$
give GPU-seconds per sample for Eq.~\ref{eq:fixedbudget}.
For a fixed mix of samples, multiplying both rates by the mean
number of supervised tokens per sample leaves $I/T$ unchanged.
When transfer keeps up, inference limits throughput for $I/T<1$
and training for $I/T>1$. We check data waits, dispatch delays and
queue occupancy as either pool speeds up.

\section{Draft Models in Production}
\label{sec:largescale}

We have used \sys{} to train draft models for Kimi~K2.5~\cite{torchspec2026blog}, \mbox{Kimi-K3}, and MiniMax-M3. We focus on
Kimi-K3 in this section because it allows us to study several draft
architectures on the same target model, including EAGLE-3, DFlash2
and DSpark~\cite{eldenk2026k3collection}.

We use the capacities recorded during training to ask whether the
same GPU allocation can keep inference and training in balance across drafts. The production
runs also differ in data and configuration. In Section~\ref{sec:eval}, we
vary the allocation while holding the training workload fixed.

\subsection{Training Scale and Resource Use}
\label{sec:k3scale}

\begin{table}[!t]
\centering
\caption{Bottlenecks across 56 runs. Each dot shows one run's
median $I/T$ on a log scale. GPU counts list inference first.}
\label{tab:k3scale}\label{tab:regimes}
\includegraphics[width=\linewidth]{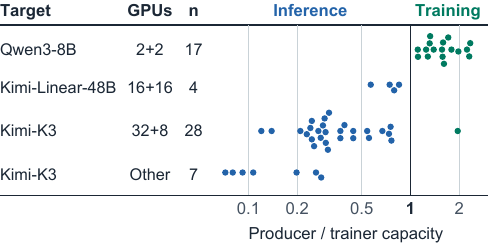}
\end{table}

Across 35 Kimi-K3 training runs, we allocated 11,773 GPU-hours
at context lengths of up to 64K tokens.\footnote{The total includes
GPU time from runs that failed or were stopped early.}
Our default configuration paired two TP8/PP2 target replicas
(32 GPUs) with eight trainer GPUs. None of these runs wrote hidden states to disk. For one EAGLE-3
training set of 150.8M tokens, storing all the states would have required
8.65\,TB.
\begin{samepage}With streaming, we configured up to 256\,GB of host memory
per pipeline stage, or 1\,TB across the two replicas.\par\end{samepage}

\subsection{Identifying the Bottleneck}
\label{sec:regime}
\label{sec:fixedcost}
\label{sec:lessons}
Target inference accounted for 79\% of allocated GPU-hours across
the 35 Kimi-K3 runs. Its measured capacity was lower than the
trainer's in 34 runs (Table~\ref{tab:regimes}). With 32 target GPUs
and eight trainer GPUs, the median $I/T$ for EAGLE-3 fell from 0.44
at 16K to 0.37 at 32K and 0.27 at 64K. On this same split, inference
limited DFlash2 ($I/T=0.12$), while training limited an EAGLE-3
variant ($I/T=1.95$).

For the latter run, Eq.~\ref{eq:fixedbudget} puts the balance point
at 27 of 40 GPUs for inference. Each TP8/PP2 replica requires 16 GPUs.
Removing one of the two replicas would halve producer capacity to
just below the original trainer capacity. We therefore compare whole
replicas when deciding which pool to expand. Section~\ref{sec:k3-scaling}
tests this decision with the workload held fixed.

\subsection{Acceptance Length and~Serving~Throughput}
\label{sec:serving}

\begin{figure*}[t]
\centering
\includegraphics[width=0.98\textwidth]{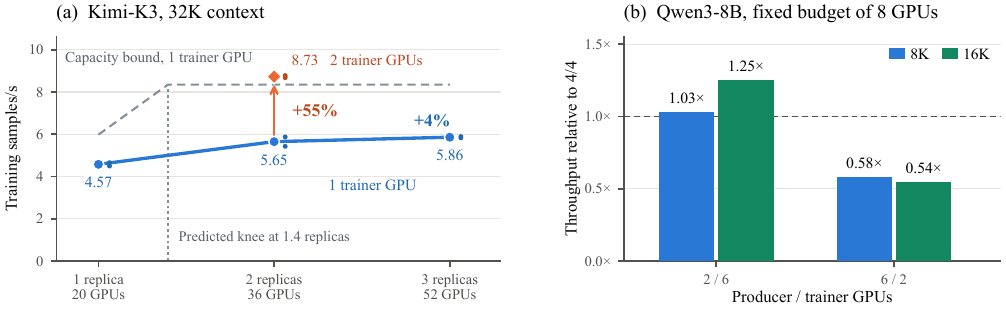}
\caption{GPU allocation for EAGLE-3 training. (a) On Kimi-K3, two target replicas
saturate a single trainer GPU. Larger markers show means and small dots show
individual runs. GPU counts include a four-GPU trainer node. (b) On
Qwen3-8B, throughput is normalized to the 4/4 split at the same context
length on the same day.}
\label{fig:allocation}
\end{figure*}

\begin{figure*}[!t]
\centering
\includegraphics[width=0.98\textwidth]{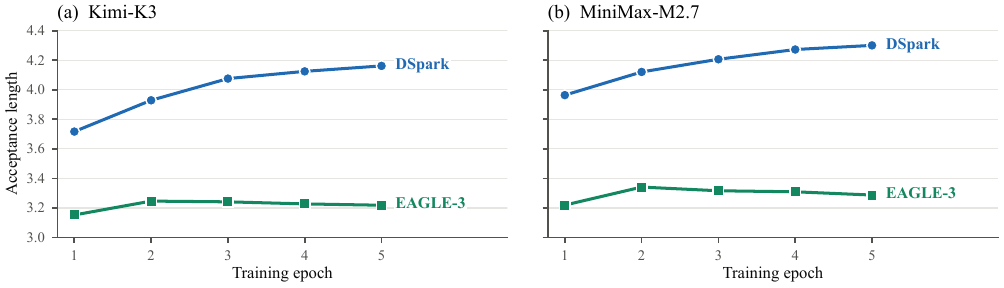}
\caption{Acceptance length of DSpark and EAGLE-3 after each training epoch on Kimi-K3
and MiniMax-M2.7.}
\label{fig:epoch-al}
\end{figure*}

\begin{table}[!t]
\centering
\caption{The released Kimi-K3 drafts. The upper panel reports acceptance length
from the model cards~\cite{lightseek2026k3eagle,lightseek2026k3dflash,lightseek2026k3dspark},
including the target token. For each concurrency in the lower panel, we
multiply the median client step rate by the mean number of tokens
committed per step at that concurrency. The last row gives the
scheduler's median acceptance length on the serving mix. All results
use temperature 1.0.}
\label{tab:serving}
\vspace{2pt}
\small
\begin{tabular}{@{}lrrr@{}}
\toprule
 & EAGLE-3 & DFlash2 & DSpark \\
Draft / verify & 3 / 4 & 7 / 8 & 7 / 8 \\
\midrule
\multicolumn{4}{@{}l}{\emph{Acceptance length, published}} \\
\addlinespace[2pt]
GSM8K & 3.556 & 5.901 & 5.290 \\
MATH-500 & 3.097 & 4.636 & 3.201 \\
AIME 2026 & 2.208 & 2.785 & 2.352 \\
HumanEval & 3.291 & 5.080 & 4.555 \\
MT-Bench & 2.794 & 3.585 & 2.864 \\
SPEED-Bench coding & 3.089 & 4.431 & 4.024 \\
SPEED-Bench RAG & 3.017 & 3.958 & 3.475 \\
SPEED-Bench QA & 2.710 & 3.213 & 3.017 \\
SPEED-Bench multilingual & 2.932 & 3.849 & 3.503 \\
SPEED-Bench writing & 2.447 & 2.780 & 2.589 \\
\addlinespace[2pt]
Mean of the ten & 2.91 & 4.02 & 3.49 \\
\midrule
\multicolumn{4}{@{}l}{\emph{Serving throughput, output tokens/s}} \\
\addlinespace[2pt]
Concurrency 1 & 163.5 & \textbf{178.7} & 146.3 \\
Concurrency 4 & 452.3 & \textbf{478.3} & 411.0 \\
Concurrency 8 & \textbf{679.9} & 642.1 & 586.7 \\
Concurrency 16 & 855.5 & \textbf{867.6} & 781.4 \\
Concurrency 32 & 1,199.4 & \textbf{1,229.1} & 1,069.8 \\
\addlinespace[2pt]
Acceptance length, this mix & 2.48 & 3.30 & 2.66 \\
\bottomrule
\end{tabular}
\end{table}

We serve Kimi-K3 in production with the three drafts in
Table~\ref{tab:serving}. To compare their throughput, we ran each draft
on eight GB300 GPUs with TP8 and an NVFP4 target. We used a tier-balanced
mix of SPEED-Bench requests at maximum reasoning effort, temperature
1.0 and top-$p$ 0.95.
DFlash2 has the longest acceptance length on all ten benchmarks
in Table~\ref{tab:serving}. Its throughput lead depends on concurrency.
On our serving mix, DFlash2 leads at concurrency 1 and 4, while EAGLE-3
leads at 8. At that concurrency, EAGLE-3's higher step rate (268 versus
192 steps/s) more than offsets its shorter acceptance length. The two drafts have similar drafting costs.
DFlash2 verifies eight positions per request, compared with four
for EAGLE-3. The larger verification batch can activate more MoE
experts in the target, increasing verification cost. At 16 and 32, their throughputs differ by less than 3\%.

Table~\ref{tab:serving} reports throughput derived from client step
rates. In a separate experiment, we ran the same engine build with
DFlash2 and with speculative decoding disabled. At concurrency 1,
DFlash2 raised the median scheduler decode rate from 80 to 168 tokens/s
(2.10$\times$). At concurrency 32, the rate rose from 1,113 to 1,295
tokens/s (1.16$\times$).

\section{Training Throughput and Cost}
\label{sec:eval}

Section~\ref{sec:largescale} identified the bottleneck in each production
run. We first ask which pool to expand on Kimi-K3 (Section~\ref{sec:k3-scaling})
and how to divide eight GPUs on Qwen3-8B (Section~\ref{sec:contrast}).
We then compare the GPU-hours and elapsed time for streaming and replay
(Section~\ref{sec:replaycost}). Finally, we measure store occupancy, the cost of publishing
hidden states, cross-node transfers, local I/O bandwidth, and capture throughput
(Section~\ref{sec:plane}). In the two scaling studies,
steady-state throughput after warm-up differed by at most 8.3\% across
repeats of a configuration.

\paragraph{Setup.}
For the Kimi-K3 scaling experiments (Section~\ref{sec:k3-scaling}), we use
GB200 NVL72 nodes with four GPUs per node and 184\,GiB per GPU. The vLLM
target engines use TP8/PP2 (16 GPUs per replica). We train an EAGLE-3 draft
with unroll depth four, a global batch of eight, a 32K context limit, flex
attention and Mooncake transfers over RDMA. The streaming and replay
experiments (Section~\ref{sec:replaycost}) use a DSpark draft and a global
batch of 128.
Qwen3-8B experiments run on two GB200 nodes (eight GPUs). We measure committed training samples
per second (Kimi-K3) or position-1 supervised tokens per second (Qwen3-8B),
and read $I$, $T$, and trainer data-wait from \sys{}'s run logs.

\subsection{Scaling GPU Pools for Kimi-K3}
\label{sec:k3-scaling}

At 32K context, a Kimi-K3 target replica produced 5.98 samples/s
in a pilot run. Two trainer GPUs could process 16.7 samples/s.
Assuming linear scaling, one trainer GPU would reach its limit
between one and two replicas. We held the global batch at eight
through gradient accumulation.

With one trainer GPU, a second replica raised throughput from 4.57
to 5.65 samples/s (Figure~\ref{fig:allocation}a). Adding a third
replica on 16 more GPUs raised it by 4\%, to 5.86 samples/s.
Activating a second trainer GPU instead raised it by 55\%, to
8.73 samples/s.

\begin{samepage}
The capacity model identified which pool to expand, but it counts
only the time each pool is busy (Section~\ref{sec:telemetry}).
Sustained throughput reached 67--77\% of the predicted rate.\par
\end{samepage}

With a single target replica, four trainer GPUs could keep up with
inference. We held the 16 target GPUs fixed and reduced the number of
trainer GPUs from eight to four. The time to process the same 768 samples,
with sequences up to 22,734 tokens, changed by less than 1\%. Reducing
the allocation from 24 to 20 GPUs increased the number of supervised
tokens processed per GPU per second by 21\%.

\subsection{Reallocating GPUs for Qwen3-8B}
\label{sec:contrast}

Training limited throughput on Qwen3-8B. We trained a one-layer
EAGLE-3 draft for 256 updates of 24 samples each on eight GPUs.
At 16K, moving two GPUs from inference to training (4/4 to 2/6)
raised throughput to $1.25\times$ the 4/4 rate and cut elapsed time
by 20\% (Figure~\ref{fig:allocation}b). At 8K, the same change
cut elapsed time by 3\%. Moving two GPUs in the opposite
direction (6/2) took $1.84\times$ as long at 16K and $1.72\times$
as long at 8K as the 4/4 runs repeated on the same day.

\subsection{Streaming or Replay}
\label{sec:replaycost}

On both targets in Figure~\ref{fig:epoch-al}, EAGLE-3 reached its highest
acceptance length after two epochs. For DSpark, acceptance length continued
to increase through the fifth epoch.

We compare streaming and replay for Kimi-K3 with a DSpark draft on GB200 GPUs.

\paragraph{Training data.}
We train the draft model on a mixture of 300K instruction examples covering
general conversation, mathematical reasoning, coding, and instruction following,
similar to Open-PerfectBlend~\cite{labonne2024openperfectblend}. The mixture
additionally includes multilingual tasks, grounded question answering, and tool
calling.

\paragraph{Evaluation protocol.}
We evaluate draft quality on SPEED-Bench~\cite{abramovich2026speedbench},
a benchmark for speculative decoding across diverse task domains. At the end
of each epoch, we report the acceptance length (AL), defined as the average
number of tokens generated per verification step, including the
target-generated token.

Keeping the states costs less than regenerating them from the second pass
over the same data. \sys{}'s store has a replay mode for this case
(Section~\ref{sec:replay}): it
writes the states to the nodes' local NVMe once, and the trainers read them
back in every pass.

\begin{samepage}
Let $P$ be the GPU-hours to capture the dataset once, $R$ the GPU-hours to
train for one pass from stored states, and $S$ the GPU-hours for one
streaming pass, including time spent waiting. Over $E$ passes, replay costs
$P+ER$ and streaming costs $ES$. If $S>R$, each pass saves $S-R$ GPU-hours.
Replay recovers the cost of capture when \mbox{$E(S-R) \geq P$}.\par
\end{samepage}

With one TP8/PP2 replica (16 GPUs) and a saver on each of four nodes,
capture took 26.97\,s per 128 samples (1,100 tokens/s per GPU).
Replay on 16 GPUs took 6.69\,s per update using states written
to a single node in an earlier run. Streaming with two
replicas and eight trainer GPUs took 12.67\,s per update, and its producers
ran at 1,170 tokens/s per GPU, within 7\% of the capture rate. An update is
128 samples, so one pass over the training set is 2,344 updates,
and at these rates it costs $P=281$, $R=70$ and $S=330$ GPU-hours. Each rate
is from one run.

\begin{table}[!ht]
\centering
\caption{Cumulative cost for Kimi-K3 DSpark on 300K examples.
Streaming uses 40 GPUs (32 target, 8 trainer) and replay uses 16
per phase. Totals use steady-state rates after startup and include
the initial capture for replay.}
\label{tab:replaycost}
\small
\begin{tabular*}{\linewidth}{@{\extracolsep{\fill}}lrrrr@{}}
\toprule
& \multicolumn{2}{c}{GPU-hours} & \multicolumn{2}{c}{Wall-clock time (h)} \\
\cmidrule(lr){2-3}\cmidrule(l){4-5}
Passes & Streaming & Replay & Streaming & Replay \\
\midrule
1 & \textbf{330} & 351 & \textbf{8.3} & 21.9 \\
2 & 660 & \textbf{420} & \textbf{16.5} & 26.3 \\
4 & 1,320 & \textbf{560} & \textbf{33.0} & 35.0 \\
5 & 1,650 & \textbf{629} & 41.3 & \textbf{39.3} \\
\midrule
Break-even & \multicolumn{2}{c}{1.08 passes} & \multicolumn{2}{c}{4.51 passes} \\
\bottomrule
\end{tabular*}
\end{table}

For this configuration, streaming uses fewer GPU-hours for one
pass. By the end of the second pass, replay has saved 240 GPU-hours
(Table~\ref{tab:replaycost}).
Streaming also depends on the split. With one replica
and 16 trainer GPUs, the trainers waited for states for about 20\,s of each
25\,s update, and a pass cost 522 GPU-hours. Replay has no split to size,
because capture and training run as separate jobs.

\begin{samepage}
Streaming overlaps inference and training without writing states
to disk. At these rates, two passes take 16.5 hours with streaming
on 40 GPUs and 26.3 hours with replay on 16 GPUs. Once the states
are on disk, each replay pass takes less time than a streaming pass.
With these GPU allocations, replay recovers the time spent on
capture during the fifth pass.\par
\end{samepage}

Streaming is particularly useful when data retention policies prohibit
persistent storage, or when training on additional examples is preferable to
making further passes over the same dataset.

\begin{samepage}
Streaming and replay can also be combined. During the first pass, \sys{}
can stream hidden states to the trainer while offloading a copy to local
NVMe for subsequent passes. This requires provisioning sufficient storage
capacity and aggregate write bandwidth to keep pace with target inference.\par
\end{samepage}

\subsection{Moving and Storing Target States}
\label{sec:plane}

\paragraph{Store occupancy and backpressure.}
In the 4/4 and 2/6 runs of Figure~\ref{fig:allocation}b, we sampled
the bytes allocated in the tensor store about every 25\,ms.
We paused admission at 48 queued samples. At 16K, their states occupy
24.0\,GiB
(Eq.~\ref{eq:statebytes}), yet peak occupancy averaged
34.2\,GiB with the 4/4 split (Table~\ref{tab:pressure}).
Dispatch frees a slot in the descriptor pool. The corresponding
states can remain in the store until the trainer reads them.
The trainers can continue processing buffered samples while the
inference manager pauses new requests. At 8K, moving two GPUs from
inference to training cut the total pause time from 414 to 8\,s,
but reduced the time for 256 updates by only 3\%
(Section~\ref{sec:contrast}).

\begin{samepage}
\paragraph{Buffering at the producer.}
A producer can have requests waiting in the queue but lack the
cache blocks to admit them while it publishes earlier results.
We submitted 64 requests of 8K tokens each to one Kimi-K3 replica
on 16 GB200 GPUs (TP8/PP2). We ran the producer without a trainer.
It published the states from a GPU buffer over NVLink.
We measured producer throughput from
submission to the release of the last request's cache blocks.
With room for three requests at a time, publishing hidden states
reduced throughput by 16.1\% relative to skipping publication.
With room for six, the gap narrowed to 3.8\%. At the smaller capacity,
synchronizing the producer's CUDA stream without transferring any
states reduced throughput by 14.9\% relative to the same baseline.\par
\end{samepage}

\begin{table}[!ht]
\centering
\caption{Qwen3-8B streaming over 256 updates. We report the mean
of three sampled peaks and the mean time admission was paused
because the descriptor pool was full. Splits list inference GPUs first.}
\label{tab:pressure}
\small
\begin{tabular*}{\linewidth}{@{\extracolsep{\fill}}lrrrr@{}}
\toprule
& \multicolumn{2}{c}{Peak store (GiB)} & \multicolumn{2}{c}{Paused (s)} \\
\cmidrule(lr){2-3}\cmidrule(l){4-5}
Context & 4/4 & 2/6 & 4/4 & 2/6 \\
\midrule
8K & 16.6 & 14.1 & 414 & 8 \\
16K & 34.2 & 28.5 & 1,533 & 262 \\
\bottomrule
\end{tabular*}
\end{table}

\begin{samepage}
\paragraph{Cross-node transfers.}
We ran a Qwen3.8-27B producer and an EAGLE-3 trainer on one GB200
GPU each, on separate nodes connected by NVLink. Over the full
14-minute run, the trainer fetched 197.7\,GB. The NVLink byte
counters at both ends agreed with this volume to within 0.01\%.
For a 529\,MB sample, the median transfer rate over 21 reads was
140.6\,GB/s. In a separate integrity check, the producer and trainer
computed matching digests for all 1,065 samples.\par
\end{samepage}

\paragraph{Local I/O bandwidth.}
We measured writes and reads separately on one GB200 node with four
7.68\,TB \mbox{Samsung PM9A3} E1.S NVMe drives (PCIe~4.0~$\times$4).
Each drive is rated for sequential writes of 4.0\,GB/s and reads
of 6.8\,GB/s. We configured two RAID~0 arrays of two drives each,
with one XFS file system per array.

Each trial used 1,536 synthetic records (about 96\,GiB). One CPU writer per
array wrote pre-encoded records. Timing ended when both writers
completed their final group commit.
We shuffled records within each array. The replay reader used
direct I/O, verified CRC32C checksums and reconstructed tensors
in host memory. Prefetching four records per array gave the highest
read rate. Table~\ref{tab:approaches} reports the peak rates across
three trials per configuration. The measurements exclude Mooncake
transfers and GPU training.

In the corresponding trials, direct I/O on the same files reached
15.40\,GB/s for writes and 26.53\,GB/s for reads. This reference
used a different read schedule with eight streams per array.

\paragraph{Distributed capture.}
With one Kimi-K3 replica on 16 GB200 GPUs, the engine produced
5.1 samples/s when streaming to 16 trainer GPUs. During capture,
a single saver writing one sample at a time could drain only
2.7 samples/s. The store peaked at 64.6\,GiB, and backpressure
limited capture to 623 tokens/s per producer GPU.

With a saver on each of four nodes, we prepared records in batches,
overlapped preparation with writes, and used CRC32C checksums.
Peak occupancy fell to 22.9\,GiB and capture throughput rose to
1,100 tokens/s per producer GPU, compared with 1,186 in the
single-replica streaming run.

\section{Adoption}
\label{sec:adoption}
We also used \sys{} to train a MiniMax-M3 draft at a context limit of
100K tokens. We ran nine target replicas with four-way tensor parallelism
(36 GPUs) and replicated the draft across 16 trainer GPUs.
CoreWeave reports using \sys{} across multiple GB300 NVL72 racks
to train a DFlash draft for Kimi K2.7 Code. Its production endpoint
pairs the NVFP4 target with this draft by default~\cite{saba2026kimi27}.
DigitalOcean reports using \sys{} to train a MiniMax-M2.5 EAGLE-3
draft for serverless inference~\cite{raha2026serverless}. For a prompt expansion task with 250K examples, fal implemented
DSpark in \sys{} to avoid storing about 38\,TB of hidden
states~\cite{eldenk2026fal}. AngelSpec retained \sys{}'s separation
of inference and training and extended the pipeline to support
additional draft architectures, including DFly~\cite{liu2026angelspec}.

\section{Discussion and Limitations}
\label{sec:limitations}

\paragraph{When colocation is enough.} When the target and draft fit on the same GPUs and their compute
requirements are well matched, colocation avoids transferring hidden
states between pools. Offloading target weights between steps can
also reduce peak memory at the cost of extra transfers. Separating
the pools lets the trainer use a different parallel layout and gives
the operator more freedom to allocate GPUs as the workload changes.

\paragraph{Online training.} The disaggregated design also lays the
foundation for online draft training. A running inference service can
act as the producer, streaming hidden states from live requests to a
separate pool of trainers. When training falls behind, the service can
reduce the fraction of requests sampled for training while continuing
to serve incoming traffic.
Aurora~\cite{wang2026aurora} trains a draft incrementally from live
inference traces.

\paragraph{Scope.} We do not compare end-to-end training throughput across frameworks or against a
colocated baseline. For serving, we compare only DFlash2 with
non-speculative decoding. Sharding does not change the computation, and we do not
study numerical differences across layouts. Worker failures are reported to
the controller, but transparent recovery and exactly-once training are not
provided.

\paragraph{Parallel layout.} With a fixed parallel
layout, the target replica is the unit of allocation. Further sharding
the target, for example with TP4 and PP6, would allow a different
allocation of GPUs between the two pools. Such configurations may
require substantial inference engine support and introduce pipeline
bubbles. We leave the joint optimization of parallel layouts and GPU
allocation to future work.

\section{Related Work}
\label{sec:related}
EAGLE-3 trains drafts on target features with training-time
test~\cite{li2025eagle3}; DFlash trains block-parallel drafts with online or
offline features~\cite{chen2026dflash}. \sys{} adapts SpecForge's PyTorch
draft trainer~\cite{li2026specforge}, whose paper evaluates colocated
training on eight H200 GPUs at 4K context.

\sys{} was released in February 2026 and announced in
March~\cite{torchspec2026blog}. NVIDIA Model Optimizer added multi-node
streaming over RDMA in June~\cite{modelopt2026streaming,nvidia2026modelopt}.
In July, Speculators added a Mooncake backend for extracting hidden
states from a running vLLM engine~\cite{speculators2026mooncake,speculators2026multinode}.
SpecForge v0.3 added disaggregated online training in
August~\cite{specforge2026v03}. A public Kimi-K3 DSpark card reports
colocated SpecForge training on sixteen GB300
GPUs~\cite{radixark2026k3dspark}. Beyond the design, this paper contributes production measurements showing that the balanced split varies across workloads, together with the requirements of operating both pools at frontier scale.

Mooncake was originally designed for LLM serving around a shared KV
cache~\cite{qin2024mooncake}. In \sys{}, the training controller
assigns samples to ranks. Each rank fetches the target states
from Mooncake by key, whether an inference engine or a replay
engine published them.
\citet{wang2026online} co-train drafts with evolving RL
policies. Frozen-target draft training needs bounded buffering and sample
accounting but not policy synchronization.

\section{Conclusion}
\sys{} separates target inference from draft training so that each pool
can use its own GPU allocation and parallel layout. Streaming lets the
trainer start as soon as the first batch is ready. When training revisits
the same examples, replay lets the trainer reuse the target states.
In our Kimi-K3 DSpark configuration, replay on 16 GPUs saves
240 GPU-hours over two passes, while streaming on 40 GPUs
finishes sooner.
\sys{} trained the production Kimi-K3 drafts at up to 64K context without
writing target states to disk. With 32 target GPUs and eight trainer GPUs,
either pool could limit throughput. Measuring both pools tells us which
one to expand.

\section*{Acknowledgments}
\addcontentsline{toc}{section}{Acknowledgments}
We thank Together AI for supporting this work. We also thank the
\sys{} community for its contributions and the teams at Inferact and fal
for sharing their experiences with \sys{}.

\phantomsection
\pdfbookmark[1]{References}{references}
\bibliographystyle{mlsys2025}
\bibliography{references}

\begin{thebibliography}{31}
\providecommand{\natexlab}[1]{#1}
\providecommand{\url}[1]{\texttt{#1}}
\expandafter\ifx\csname urlstyle\endcsname\relax
  \providecommand{\doi}[1]{doi: #1}\else
  \providecommand{\doi}{doi: \begingroup \urlstyle{rm}\Url}\fi

\bibitem[Abramovich et~al.(2026)Abramovich, Ashkenazi, Putterman, Chislett, Mitra, Darvish~Rouhani, Zilberstein, and Geifman]{abramovich2026speedbench}
Abramovich, T., Ashkenazi, M., Putterman, I., Chislett, B., Mitra, T., Darvish~Rouhani, B., Zilberstein, R., and Geifman, Y.
\newblock {SPEED-Bench}: A unified and diverse benchmark for speculative decoding.
\newblock In \emph{Proceedings of the 43rd International Conference on Machine Learning}, volume 306 of \emph{Proceedings of Machine Learning Research}, pp.\  240--267. PMLR, 2026.
\newblock URL \url{https://proceedings.mlr.press/v306/abramovich26a.html}.

\bibitem[Chen et~al.(2023)Chen, Borgeaud, Irving, Lespiau, Sifre, and Jumper]{chen2023accelerating}
Chen, C., Borgeaud, S., Irving, G., Lespiau, J.-B., Sifre, L., and Jumper, J.
\newblock Accelerating large language model decoding with speculative sampling.
\newblock \emph{arXiv preprint arXiv:2302.01318}, 2023.

\bibitem[Chen et~al.(2026)Chen, Liang, and Liu]{chen2026dflash}
Chen, J., Liang, Y., and Liu, Z.
\newblock {DFlash}: Block diffusion for flash speculative decoding.
\newblock \emph{arXiv preprint arXiv:2602.06036}, 2026.

\bibitem[Cheng et~al.(2026)Cheng, Yu, Shao, Li, Xiong, Qian, Zhu, Ma, Zhang, Ye, Chen, Deng, Yu, Dai, Zhang, Wei, Tan, Yang, Xu, Wu, Xu, Wang, Chen, Tian, Bi, Hao, Chen, Cao, Zhang, Xu, Zhang, Zhao, and Liang]{cheng2026dspark}
Cheng, X., Yu, X., Shao, C., Li, J., Xiong, Y., Qian, Y., Zhu, J., Ma, S., Zhang, X., Ye, J., Chen, Q., Deng, C., Yu, J., Dai, D., Zhang, Z., Wei, Y., Tan, Y., Yang, W., Xu, R., Wu, Y., Xu, Z., Wang, X., Chen, M., Tian, R., Bi, X., Hao, Z., Chen, S., Cao, H., Zhang, W., Xu, A., Zhang, H., Zhao, D., and Liang, W.
\newblock {DSpark}: Confidence-scheduled speculative decoding with semi-autoregressive generation.
\newblock \emph{arXiv preprint arXiv:2607.05147}, 2026.

\bibitem[Eldenk(2026)]{eldenk2026fal}
Eldenk, D.
\newblock How we achieved 1000 tok/s and 16x throughput with {DSpark} for {Ideogram V4} prompt expander.
\newblock fal Blog, \url{https://blog.fal.ai/how-we-achieved-1000-tok-s-and-16x-throughput-with-dspark-for-ideogram-v4-prompt-expander/}, July 2026.
\newblock Published July 8, 2026; accessed October 30, 2026.

\bibitem[Eldenk \& {TorchSpec Team}(2026)Eldenk and {TorchSpec Team}]{eldenk2026k3collection}
Eldenk, D. and {TorchSpec Team}.
\newblock Releasing {Kimi K3} draft collection: Efficient draft training in {TorchSpec}.
\newblock LightSeek Foundation Blog, \url{https://lightseek.org/blog/kimi-k3-draft-collection.html}, September 2026.
\newblock Published September 3, 2026; accessed October 30, 2026.

\bibitem[Kwon et~al.(2023)Kwon, Li, Zhuang, Sheng, Zheng, Yu, Gonzalez, Zhang, and Stoica]{kwon2023vllm}
Kwon, W., Li, Z., Zhuang, S., Sheng, Y., Zheng, L., Yu, C.~H., Gonzalez, J., Zhang, H., and Stoica, I.
\newblock Efficient memory management for large language model serving with {PagedAttention}.
\newblock In \emph{ACM Symposium on Operating Systems Principles (SOSP)}, 2023.

\bibitem[Labonne(2024)]{labonne2024openperfectblend}
Labonne, M.
\newblock {Open-PerfectBlend}.
\newblock Hugging Face dataset, \url{https://huggingface.co/datasets/mlabonne/open-perfectblend}, 2024.

\bibitem[Leviathan et~al.(2023)Leviathan, Kalman, and Matias]{leviathan2023fast}
Leviathan, Y., Kalman, M., and Matias, Y.
\newblock Fast inference from transformers via speculative decoding.
\newblock In \emph{International Conference on Machine Learning (ICML)}, 2023.

\bibitem[Li et~al.(2026)Li, Wang, Zhu, Wang, Yin, Shi, Chen, Dong, Chen, Pan, Li, Xie, Zhang, Yu, Wen, Tsang, and Zhang]{li2026specforge}
Li, S., Wang, C., Zhu, Y., Wang, Y., Yin, F., Shi, S., Chen, Y., Dong, X., Chen, Q., Pan, J., Li, J., Xie, L., Zhang, Y., Yu, L., Wen, Y., Tsang, I., and Zhang, T.
\newblock {SpecForge}: A flexible and efficient open-source training framework for speculative decoding.
\newblock \emph{arXiv preprint arXiv:2603.18567}, 2026.

\bibitem[Li et~al.(2025)Li, Wei, Zhang, and Zhang]{li2025eagle3}
Li, Y., Wei, F., Zhang, C., and Zhang, H.
\newblock {EAGLE-3}: Scaling up inference acceleration of large language models via training-time test.
\newblock \emph{arXiv preprint arXiv:2503.01840}, 2025.

\bibitem[{LightSeek}(2026{\natexlab{a}})]{lightseek2026k3dflash}
{LightSeek}.
\newblock {Kimi-K3 DFlash2 Draft}.
\newblock Hugging Face model card, \url{https://huggingface.co/lightseekorg/kimi-k3-dflash2/blob/e77935fb4804e17eb55085bffd045eae1d779769/README.md}, 2026{\natexlab{a}}.
\newblock Pinned model-card snapshot; accessed October 30, 2026.

\bibitem[{LightSeek}(2026{\natexlab{b}})]{lightseek2026k3dspark}
{LightSeek}.
\newblock {Kimi-K3 DSpark}.
\newblock Hugging Face model card, \url{https://huggingface.co/lightseekorg/kimi-k3-dspark/blob/3db4c37d19e0dd945194b07d8219cdf52cb3a24c/README.md}, 2026{\natexlab{b}}.
\newblock Pinned model-card snapshot; accessed October 30, 2026.

\bibitem[{LightSeek}(2026{\natexlab{c}})]{lightseek2026k3eagle}
{LightSeek}.
\newblock {kimi-k3-eagle3-mla}.
\newblock Hugging Face model card, \url{https://huggingface.co/lightseekorg/kimi-k3-eagle3-mla/blob/4c48d2bb72134094340067e3012ebe0e822fac37/README.md}, 2026{\natexlab{c}}.
\newblock Pinned model-card snapshot; accessed October 30, 2026.

\bibitem[Little(1961)]{little1961queue}
Little, J. D.~C.
\newblock A proof for the queuing formula: {$L = \lambda W$}.
\newblock \emph{Operations Research}, 9\penalty0 (3):\penalty0 383--387, 1961.
\newblock URL \url{https://doi.org/10.1287/opre.9.3.383}.

\bibitem[Liu et~al.(2026)Liu, Cen, Shi, Qin, Zhang, Liu, Fan, Zhao, Xie, Zhang, Liu, Yu, and Zhu]{liu2026angelspec}
Liu, H., Cen, R., Shi, J., Qin, G., Zhang, J., Liu, T., Fan, R., Zhao, G., Xie, R., Zhang, K., Liu, S., Yu, G., and Zhu, J.
\newblock {AngelSpec}: Towards real-world high performance inference with speculative decoding.
\newblock \emph{arXiv preprint arXiv:2607.25852}, 2026.

\bibitem[Moritz et~al.(2018)Moritz, Nishihara, Wang, Tumanov, Liaw, Liang, Elibol, Yang, Paul, Jordan, and Stoica]{moritz2018ray}
Moritz, P., Nishihara, R., Wang, S., Tumanov, A., Liaw, R., Liang, E., Elibol, M., Yang, Z., Paul, W., Jordan, M.~I., and Stoica, I.
\newblock Ray: A distributed framework for emerging {AI} applications.
\newblock In \emph{USENIX Symposium on Operating Systems Design and Implementation (OSDI)}, 2018.

\bibitem[{NVIDIA}(2025)]{nvidia2025dgxgb200}
{NVIDIA}.
\newblock {DGX SuperPOD} reference architecture featuring {NVIDIA DGX GB200}.
\newblock \href{https://docs.nvidia.com/dgx-superpod/reference-architecture-scalable-infrastructure-gb200/latest/dgx-superpod-components.html}{{DGX GB200} Compute Tray}, 2025.

\bibitem[{NVIDIA}(2026)]{nvidia2026modelopt}
{NVIDIA}.
\newblock {Model Optimizer}: Speculative decoding examples.
\newblock GitHub documentation, \url{https://github.com/NVIDIA/Model-Optimizer/blob/main/examples/speculative_decoding/README.md}, 2026.
\newblock Accessed October 30, 2026.

\bibitem[{NVIDIA Model Optimizer Contributors}(2026)]{modelopt2026streaming}
{NVIDIA Model Optimizer Contributors}.
\newblock Specdec streaming: {RDMA} + multinode.
\newblock GitHub pull request 1611, \url{https://github.com/NVIDIA/Model-Optimizer/pull/1611}, June 2026.
\newblock Merged June 10, 2026.

\bibitem[Qin et~al.(2025)Qin, Li, He, Cui, Ren, Zhang, Wu, Zheng, and Xu]{qin2024mooncake}
Qin, R., Li, Z., He, W., Cui, J., Ren, F., Zhang, M., Wu, Y., Zheng, W., and Xu, X.
\newblock Mooncake: Trading more storage for less computation --- a {KVCache}-centric architecture for serving {LLM} chatbot.
\newblock In \emph{23rd USENIX Conference on File and Storage Technologies (FAST 25)}, pp.\  155--170, 2025.
\newblock URL \url{https://www.usenix.org/conference/fast25/presentation/qin}.

\bibitem[{RadixArk}(2026)]{radixark2026k3dspark}
{RadixArk}.
\newblock {Kimi-K3-DSpark}: Training details.
\newblock Hugging Face model card, \url{https://huggingface.co/RadixArk/Kimi-K3-DSpark}, 2026.
\newblock Accessed October 30, 2026.

\bibitem[Raha \& Dutt(2026)Raha and Dutt]{raha2026serverless}
Raha, D. and Dutt, B.
\newblock How we built the most performant {DeepSeek V3.2}, {MiniMax-M2.5} and {Qwen 3.5 397B} on {DigitalOcean Serverless Inference}.
\newblock DigitalOcean Blog, \url{https://www.digitalocean.com/blog/how-we-built-fastest-deepseek-minimax-qwen-on-blackwell-ultra}, April 2026.
\newblock Updated April 29, 2026; accessed October 30, 2026.

\bibitem[Saba(2026)]{saba2026kimi27}
Saba, S.
\newblock {Kimi K2.7 Code} now available on serverless inference with leading benchmark price-performance.
\newblock CoreWeave Blog, \url{https://www.coreweave.com/blog/kimi-k2-7-code-now-available-on-serverless-inference-with-leading-benchmark-price-performance}, June 2026.
\newblock Published June 18, 2026; accessed October 30, 2026.

\bibitem[{Speculators Contributors}(2026{\natexlab{a}})]{speculators2026mooncake}
{Speculators Contributors}.
\newblock Add {Mooncake} hidden states extraction backend.
\newblock GitHub pull request 836, \url{https://github.com/vllm-project/speculators/pull/836}, July 2026{\natexlab{a}}.
\newblock Merged July 31, 2026.

\bibitem[{Speculators Contributors}(2026{\natexlab{b}})]{speculators2026multinode}
{Speculators Contributors}.
\newblock Multi-node training.
\newblock Speculators documentation, \url{https://docs.vllm.ai/projects/speculators/en/latest/user_guide/tutorials/multi_node_training/}, 2026{\natexlab{b}}.
\newblock Accessed October 30, 2026.

\bibitem[{The SpecForge Team}(2026)]{specforge2026v03}
{The SpecForge Team}.
\newblock {SpecForge} v0.3.0: a unified disaggregated and colocated speculative decoding stack, and new open {SpecBundle} draft models.
\newblock LMSYS Blog, \url{https://www.lmsys.org/blog/2026-08-04-specforge-v0-3}, August 2026.

\bibitem[{TorchSpec Team} \& {Mooncake Team}(2026){TorchSpec Team} and {Mooncake Team}]{torchspec2026blog}
{TorchSpec Team} and {Mooncake Team}.
\newblock {TorchSpec}: Speculative decoding training at scale.
\newblock PyTorch Blog, \url{https://pytorch.org/blog/torchspec-speculative-decoding-training-at-scale/}, March 2026.

\bibitem[Wang et~al.(2026{\natexlab{a}})Wang, Bie, Li, Zhou, Shao, Wang, Liu, Wu, May, Yanamandra, Zhang, Dao, Liang, Athiwaratkun, Song, Xu, and Wu]{wang2026aurora}
Wang, J., Bie, F., Li, J., Zhou, Z., Shao, Z., Wang, Y., Liu, Y., Wu, Q., May, A., Yanamandra, S., Zhang, C., Dao, T., Liang, P., Athiwaratkun, B., Song, S.~L., Xu, C., and Wu, X.
\newblock When {RL} meets adaptive speculative training: A unified training-serving system.
\newblock In \emph{Proceedings of the International Conference on Machine Learning (ICML)}, 2026{\natexlab{a}}.
\newblock arXiv:2602.06932.

\bibitem[Wang et~al.(2026{\natexlab{b}})Wang, Qiu, Zhang, Yu, and Lai]{wang2026online}
Wang, Z., Qiu, Z., Zhang, Y., Yu, S., and Lai, J.
\newblock Online draft co-training for speculative decoding in large-scale, long-context {RL} post-training.
\newblock \emph{arXiv preprint arXiv:2609.07108}, 2026{\natexlab{b}}.

\bibitem[Zheng et~al.(2024)Zheng, Yin, Xie, Sun, Huang, Yu, Cao, Kozyrakis, Stoica, Gonzalez, Barrett, and Sheng]{zheng2024sglang}
Zheng, L., Yin, L., Xie, Z., Sun, C., Huang, J., Yu, C.~H., Cao, S., Kozyrakis, C., Stoica, I., Gonzalez, J.~E., Barrett, C., and Sheng, Y.
\newblock {SGLang}: Efficient execution of structured language model programs.
\newblock In \emph{Advances in Neural Information Processing Systems (NeurIPS)}, 2024.

\end{thebibliography}
\onecolumn
\appendix
\setcounter{figure}{0}
\setcounter{table}{0}
\renewcommand{\thefigure}{A\arabic{figure}}
\renewcommand{\thetable}{A\arabic{table}}
\renewcommand{\theHfigure}{app.\arabic{figure}}
\renewcommand{\theHtable}{app.\arabic{table}}
\providecommand{\supplementtitle}{}
\section{\supplementtitle Draft Model Training Ablations}
\label{app:ablations}

\begin{figure}[H]
\centering
\includegraphics[width=0.89\linewidth]{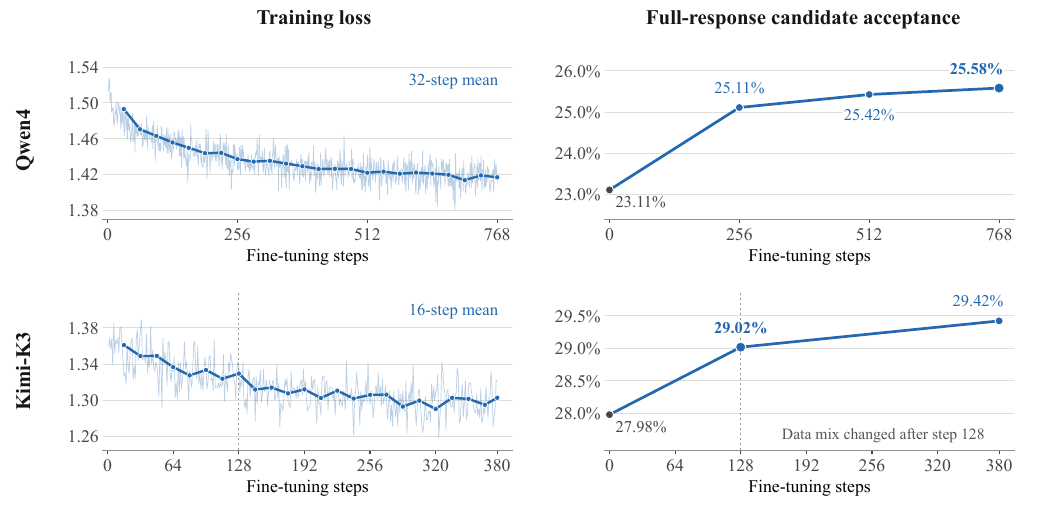}
\caption{Long reasoning. Step 0 is the pretrained draft. Qwen4 uses a separate run on a larger training set. The Kimi-K3 curve extends the long reasoning run in Table~\ref{tab:app-domain}.}
\label{fig:app-long}
\end{figure}

\noindent
\begin{minipage}[t]{0.48\textwidth}
\subsection{Effect of Anchor Sampling on Multi-Epoch Training}
\label{app:anchors}
To test whether undersampling anchor positions could explain the gains
from additional epochs, we set the maximum number of anchors per
response to 64, 512, or 1,024. We held the data order and learning rate
schedule fixed.

At all three settings, mean training loss decreased through the fifth
epoch on both Qwen4 and Kimi-K3 (Figure~\ref{fig:app-anchor}).

\begin{figure}[H]
\centering
\includegraphics[width=\linewidth]{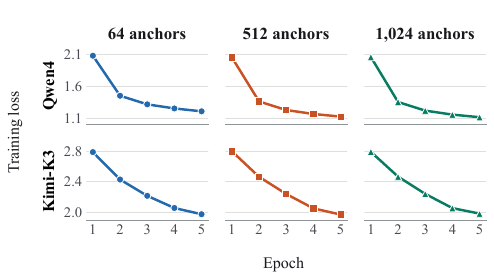}
\caption{DSpark training loss over five epochs. Each row uses the same vertical scale across anchor caps.}
\label{fig:app-anchor}
\end{figure}

In a separate ablation, resampling anchors gave no consistent
improvement over reusing the first epoch's anchor positions. With
resampling, acceptance length changed from 2.772 to 2.741 after two
epochs on Qwen4 and from 1.568 to 1.570 after five epochs on Kimi-K3.
\end{minipage}\hfill
\begin{minipage}[t]{0.48\textwidth}
\subsection{Domain-Specific Fine-Tuning}
\label{app:domains}
We compared domain-specific fine-tuning with continued training on
examples drawn from the original pretraining mixture. For each DSpark
draft, we held the initial checkpoint, learning rate schedule, and
number of updates fixed. The number of supervised tokens varied across
runs.

The long reasoning workload includes repository-level bug fixes,
incident diagnosis, and performance regression analysis. We generated
responses with each target model and prioritized those with more than
8,192 reasoning tokens for training. The evaluation set consists of 512
prompts from 368 held-out repositories.

We measured the fraction of proposed tokens accepted by the target over
the full response. Fine-tuning on Chinese coding tasks gave the largest
gain for both targets (Table~\ref{tab:app-domain}). On a separate
writing workload, both paired 95\% confidence intervals for the
difference included zero.

\begin{table}[H]
\centering
\caption{Gain in full-response candidate acceptance over continued general training, in percentage points. Each workload has 512 held-out prompts.}
\label{tab:app-domain}
\small
\begin{tabular*}{\linewidth}{@{\extracolsep{\fill}}lrrr@{}}
\toprule
Workload & Steps & Qwen4 & Kimi-K3 \\
\midrule
Long reasoning & 128 & $+1.21$ & $+0.99$ \\
Chinese coding & 128 & $+1.74$ & $+2.15$ \\
Roleplay & 64 & $+0.55$ & $+0.59$ \\
\bottomrule
\end{tabular*}
\end{table}

On long reasoning tasks, most of the gain over the pretrained draft
occurred within 256 updates on Qwen4 and 128 on Kimi-K3
(Figure~\ref{fig:app-long}).
\end{minipage}

\clearpage
\providecommand{\sys}{TorchSpec}
\section{Implementation Considerations}
\label{app:implementation}

\subsection{Hidden-State Capture across Pipeline Stages}
\label{app:pipeline-capture}
The hidden states supplied to the draft should be independent of how the
target model is partitioned across pipeline stages. In Kimi-K3,
attention over residuals (AttnRes) combines the outputs of completed
residual blocks with the running sum in the current block. The draft
uses this mixture before the target layer applies its input
normalization.

When the consuming layer starts a new pipeline stage, the preceding
stage holds the residuals but lacks the weights for the mixture. The
running sum alone has the expected shape but omits the contributions of
the completed blocks. \sys{} keeps a copy of the layer's AttnRes
normalization and projection vectors on the preceding stage. This stage
computes the mixture for the draft without modifying the residual state
passed to the next stage.

\subsection{Tokenization and Supervision Alignment}
\label{app:tokenization-alignment}
For a given prompt, the target model should receive the same sequence of
token IDs during draft training as it does at serving time. The loss
mask must also identify the supervised response tokens in the sequence
used to compute the target hidden states.

When the token sequence is known before inference, \sys{} stores a
packed loss mask in the sample descriptor. The mask records the lengths
of alternating masked and supervised spans. For a prompt followed by a
single fully supervised response, the trainer can reconstruct the mask
from just two integers, the prompt length and the response length.

For multimodal inputs, an image placeholder can expand into a variable
number of tokens, shifting the response boundaries. To use the same
tokenizer and media processor as in serving, \sys{} can defer
tokenization to the inference engine. The data loader applies the target
model's chat template and passes the formatted conversation and media to
the engine. After the engine expands the placeholders, the trainer
identifies the assistant responses in the resulting token sequence and
constructs the loss mask from those spans.

\end{document}